\documentclass[aps,pre,twocolumn,superscriptaddress,amsmath,amssymb,nofootinbib]{revtex4-2}

\usepackage{bm,booktabs,array,graphicx,xcolor}
\usepackage[colorlinks=true,linkcolor=blue!50!black,citecolor=blue!50!black,urlcolor=blue!50!black]{hyperref}

\newcommand{\dd}{\mathrm{d}}
\newcommand{\hatd}{\hat{\mathbf d}}

\begin{document}

\title{Cultural sorting of mobile agents into bound domains}

\author{Eric A. Rozan}
\affiliation{Centro At\'omico Bariloche and Instituto Balseiro, Comisi\'on Nacional de Energ\'ia At\'omica,
Universidad Nacional de Cuyo, CONICET, 8400 San Carlos de Bariloche, R\'io Negro, Argentina}
\author{Marcelo N. Kuperman}
\affiliation{Centro At\'omico Bariloche and Instituto Balseiro, Comisi\'on Nacional de Energ\'ia At\'omica,
Universidad Nacional de Cuyo, CONICET, 8400 San Carlos de Bariloche, R\'io Negro, Argentina}

\date{\today}

\begin{abstract}
We study a simple model in which agents with an Axelrod-type culture move in the open plane under the swarmalator force of O'Keeffe, Hong, and Strogatz. The attraction between two agents does not decay with distance and grows with their cultural affinity, while imitation, subject to a conformity rule, acts only between agents in contact. For fixed cultures we show that the agents form a single cluster whose radius is inversely proportional to the mean attraction, and that a population with several cultures splits into compact domains that remain bound to each other, at distances that decrease with their cultural overlap. When culture and space coevolve, the affinity compresses the cluster, which would favor consensus, but it also sorts the agents into these domains. The gaps between domains remove the contacts between cultures that share few traits, and conformity freezes the contacts that remain. Without conformity, the disconnection requires a contact radius smaller than the gaps between domains that share traits. Unless culture evolves much faster than the agents rearrange, the population ends spatially aggregated but culturally disconnected, without any rule of segregation or rewiring.
\end{abstract}

\maketitle

% =====================================================================
\section{Introduction}
\label{sec:intro}

Synchronization, collective motion and cultural dissemination are three classical examples of systems in which simple local rules give rise to global order, and the three have developed largely apart.
The Kuramoto model~\cite{kuramoto1975,strogatz2003} describes phase locking without space, while flocking
models~\cite{reynolds1987,vicsek1995} describe the spatial alignment of agents with minimal internal states.
\emph{Swarmalators}~\cite{okeeffe2017} combine both ingredients. In this model the position $\mathbf x_i$ and the phase $\phi_i$ of each agent are mutually coupled. The spatial attraction depends on phase similarity, and the phase dynamics depends on proximity.
Later works studied swarmalators on rings~\cite{okeeffe2022,yoon2022} and the effect of noise, forcing and higher-order
interactions~\cite{anwar2024}, which can turn continuous transitions into abrupt
ones~\cite{skardal2020,battiston2021}.

Axelrod's model~\cite{axelrod1997} addresses an analogous question for discrete internal states.
Each agent carries $q$ cultural features with $r$ possible traits each, two agents interact with a probability equal to their cultural overlap (homophily), and in each interaction one agent copies a feature in which they differ.
On lattices and networks the model displays a transition between a monocultural and a multicultural frozen state, which is reported to be discontinuous for $q>2$~\cite{castellano2000}, and it admits a plethora of extensions, including
noise-driven transitions~\cite{klemm2003} and cultural drift~\cite{centola2007}. In some variants a local majority governs the copy~\cite{kuperman2006,flache2011}, and cultural change requires local support. This is the conformity rule that we use here (see also Ref.~\cite{kuperman2011}).

The coupling between cultural dynamics and spatial sorting has a long history in the social sciences.
Schelling-type segregation~\cite{schelling1971}, the Axelrod--Schelling model~\cite{gracia2009}, the coevolution of cultural groups~\cite{centola2007}
and the models of local convergence with global diversity~\cite{flache2011} combine homophily with a rearrangement of the agents in space or in a network.
The studies of opinion and cultural dynamics on adaptive networks~\cite{gross2008,holme2006,vazquez2008,gracia2011} address the same coupling through an explicit rewiring of links, and find a fragmentation transition in which the network splits into internally homogeneous components.

In the present work we study this coupling within the swarmalator formulation. The agents move continuously in open space under an all-to-all force that depends on their cultural affinity, the spatial dynamics derives from an energy function, and the contact network is a random geometric graph whose links appear and disappear as the agents move.
This off-lattice formulation differs in two respects from the models of mobility on a lattice and from the adaptive networks. The motion responds to a global force, and an agent feels all the agents of similar culture even if it has no contact with them, whereas imitation acts only between agents in contact. Besides, the density, and with it the number of contacts, results from the dynamics instead of being fixed by a lattice.
It is not the intention of this model to describe any particular social system. Its more modest goal is to show which general features follow from two very simple assumptions, a cultural attraction and an imitation rule that acts only between agents in contact.

Several ingredients of the problem are known. Sorting under homophilic attraction, absorbing cultural states, homogeneous cultural domains and the fragmentation of networks by mobility all have antecedents in the works cited above. What we add is a specific mechanism and its quantitative description. The non-decaying force produces a single compact cluster whose size depends on the mean cultural affinity, so that global coherence compresses the swarm and increases the local connectivity (Sec.~\ref{sec:cluster}). If nothing else happened, this compression would move the population toward consensus (Sec.~\ref{sec:frozen}). The same affinity, however, sorts the agents into compact domains that stay bound to each other at distances set by their cultural overlap, and the gaps between domains remove the contacts between cultures that share few traits (Sec.~\ref{sec:coev}). Conformity completes the disconnection, since it freezes the contacts between cultures that share more traits and remain close. The competition between compression and sorting, and the joint action of the gaps and of conformity, are the thread of this work. Except when culture evolves much faster than the swarm, the population remains spatially aggregated but culturally disconnected, without any explicit rule of segregation or rewiring.

The paper is organized as follows. After introducing the model in Sec.~\ref{sec:model}, in Sec.~\ref{sec:cluster} we keep the cultures fixed and analyze how the agents arrange in space, and in Sec.~\ref{sec:frozen} we keep the positions fixed and build an adiabatic closure that isolates the effect of compression. Section~\ref{sec:coev} contains the main result, the coevolution of culture and space. We discuss the relation with other models in Sec.~\ref{sec:disc} and summarize our findings in Sec.~\ref{sec:concl}. The appendices contain the derivation of the cluster radius and further results for frozen positions.

% =====================================================================
\section{Model}
\label{sec:model}

\subsection{Agents and cultures}
We consider $N$ agents that move in the open plane $\mathbb R^2$, without boundaries or periodic images.
Each agent $i$ has a position $\mathbf x_i$ and a cultural vector
\begin{equation}
\mathbf f_i=(f_{i1},\dots,f_{iq}),\qquad f_{im}\in\{0,1,\dots,r-1\},
\label{eq:culture}
\end{equation}
with $q$ features and $r$ traits per feature. We write $\mathbf d_{ij}=\mathbf x_j-\mathbf x_i$, $d_{ij}=|\mathbf d_{ij}|$ and $\hatd_{ij}=\mathbf d_{ij}/d_{ij}$.
The initial positions are uniformly distributed in a disk of radius $R_0$, and the initial cultures are uniformly distributed in $\{0,\dots,r-1\}^q$.
We measure the affinity between two agents with the normalized Hamming similarity
\begin{equation}
S_{ij}=1-\frac{\Delta_{ij}}{q},\qquad
\Delta_{ij}=\sum_{m=1}^{q}\bigl(1-\delta_{f_{im},f_{jm}}\bigr),
\label{eq:affinity}
\end{equation}
so that $S_{ij}\in\{0,1/q,\dots,1\}$ is symmetric. Pairs with $S_{ij}=1$ (identical agents) and pairs with $S_{ij}=0$ (no overlap) are culturally inert. For uniform random cultures $qS_{ij}\sim\mathrm{Binomial}(q,1/r)$, and the initial mean overlap is $\Phi=\langle S\rangle=1/r$. We measure consensus with the rescaled overlap $\tilde\Phi=(\Phi-1/r)/(1-1/r)$, which is $0$ in the initial state and $1$ at consensus.

\subsection{Spatial dynamics}
The positions evolve according to
\begin{equation}
\dot{\mathbf x}_i=\frac1N\sum_{j\neq i}\Bigl[a_{ij}-\frac{B}{d_{ij}}\Bigr]\hatd_{ij},
\qquad a_{ij}=A+J\,S_{ij},
\label{eq:motion}
\end{equation}
where $A>0$ is a baseline attraction, $J$ is the affinity coupling ($J>0$ means that like attracts like) and $B>0$ is the strength of the repulsion.
The attraction has a constant magnitude, independent of distance, and the repulsion follows the $1/d$ law of the two-dimensional swarmalators.
Equation~\eqref{eq:motion} is the 2D swarmalator model~\cite{okeeffe2017} with $\cos(\phi_j-\phi_i)\to S_{ij}$. The main difference is that $S_{ij}$ is bounded and discrete, and it changes in jumps.
In the numerical integration we replace $d$ by $\sqrt{d^2+\epsilon^2}$ in the force to avoid the singularity.

\subsection{Cultural dynamics}
\label{sec:cultdyn}
The cultural updates are asynchronous and occur in continuous time. Each agent attempts an update as an independent Poisson process of rate $\nu$. This rate is a control parameter and does not depend on the integration step.
An attempt of agent $i$ proceeds in the following way.
\begin{enumerate}
\item We build the set $\mathcal N_i=\{j\ne i:\ d_{ij}<r_c\}$. If it is empty, nothing happens.
\item We choose $j\in\mathcal N_i$ at random.
\item The interaction takes place with probability $S_{ij}$ (homophily), as in Axelrod's model. If $S_{ij}=1$ there is nothing to copy.
\item We choose at random a feature $m$ with $f_{im}\neq f_{jm}$. We call $\sigma_j=f_{jm}$ the trait that $i$ would adopt and $\sigma_i=f_{im}$ its current trait.
\item \emph{Conformity}. We call $n_\sigma=\#\{l\in\mathcal N_i:\ f_{lm}=\sigma\}$ the number of neighbors that hold trait $\sigma$ on feature $m$ ($n_{\sigma_j}\ge1$, since $j\in\mathcal N_i$).
Agent $i$ accepts the copy $f_{im}\leftarrow\sigma_j$ only if $n_{\sigma_j}>n_\sigma$ for every other trait $\sigma\ne\sigma_j$, i.e. only if $\sigma_j$ is the strictly most frequent trait in the neighborhood (strict plurality, ties block the copy). Otherwise the attempt fails (a \emph{veto}).
\end{enumerate}
Strict plurality is our main rule. For comparison we also consider \emph{strict majority} ($n_{\sigma_j}>|\mathcal N_i|/2$) and \emph{no conformity} (the original Axelrod rule, without step 5). For $r=2$ majority and plurality coincide.
Culture and space evolve simultaneously. We integrate Eq.~\eqref{eq:motion} with forward Euler, with time step $\Delta t=0.05$ ($0.02$ for $J\ge5$) and $\epsilon=0.01$, and in each step we draw a Poisson number of cultural attempts with mean $N\nu\Delta t$, each one for a uniformly chosen agent. Forces and contacts use the positions at the beginning of the step, and each event uses the cultures at the moment it occurs.

\subsection{Parameters}
Culture acts on space through the coefficients $a_{ij}$, and space acts on culture through the neighborhoods $\mathcal N_i$.
Taking $B/A$ as unit of length and $B/A^2$ as unit of time, the model has the independent dimensionless parameters of Table~\ref{tab:params}, where $\tau_s=cB/\bar a^{2}$ is the relaxation time of the cluster (Sec.~\ref{sec:cluster}).
Since the force is all-to-all with a $1/N$ normalization, $N$ does \emph{not} set a length. It sets the number of agents in a fixed area and, as a consequence, the cultural degree (Sec.~\ref{sec:degree}).
We also use two reference models with frozen positions and the same cultural rule, \textbf{M0}, a random geometric graph with positions uniformly distributed in a disk, and \textbf{M1}, the relaxed cluster of the spatial dynamics with $J=0$, in which the positions do not depend on culture.
In both models we tune $r_c$ to obtain a target mean degree.

\begin{widetext}

\begin{table}[h]
\centering
\small
\caption{Dimensionless parameters of the model.}
\label{tab:params}
\begin{tabular}{@{}ll@{}}
\toprule
Symbol & Meaning\\\midrule
$J/A$ & affinity coupling relative to baseline attraction\\
$N$ & number of agents (cluster size independent of $N$, density not)\\
$r_cA/B$ & cultural radius in units of the baseline cluster scale\\
$\Theta=\nu\,\tau_s$ & cultural attempts per agent per relaxation time\\
$q,\ r$ & cultural dimension, diversity\\
$R_0A/B$ & size of the initial region\\
\bottomrule
\end{tabular}
\end{table}
\end{widetext}
% =====================================================================
\section{Spatial structure}
\label{sec:cluster}
In this section we keep the cultures fixed and analyze how the agents arrange in space. We find a single cluster whose size depends on the mean affinity and, when there are several cultures, compact domains placed at fixed distances from each other. These length scales are the basis of Secs.~\ref{sec:frozen} and~\ref{sec:coev}.

\subsection{Gradient structure}
\label{sec:gradient}
We define the pair potential $V(d;a)=a\,d-B\ln d$, with $V'(d)=a-B/d$ (positive $=$ attractive), and the energy
\begin{equation}
\mathcal U=\frac1N\sum_{i<j}V(d_{ij};a_{ij}),\qquad a_{ij}=A+JS_{ij}.
\label{eq:energy}
\end{equation}
Since $\nabla_{\mathbf x_i}d_{ij}=-\hatd_{ij}$, we obtain $-\nabla_{\mathbf x_i}\mathcal U=\frac1N\sum_{j\ne i}[a_{ij}-B/d_{ij}]\hatd_{ij}$, so that Eq.~\eqref{eq:motion} is the gradient flow $\dot{\mathbf x}_i=-\nabla_{\mathbf x_i}\mathcal U$.
This property relies on the symmetry $S_{ij}=S_{ji}$ (reciprocity). While the cultures remain fixed, $\dot{\mathcal U}=-\sum_i|\dot{\mathbf x}_i|^2\le0$, and the trajectories relax to a local minimum, without limit cycles or sustained motion.
Reciprocity also implies that the center of mass is conserved.

Each cultural event changes the coefficients $a_{ij}$ and, with them, the energy function, so $\mathcal U$ is a Lyapunov function only for the motion between events. The outcome of the coupled dynamics depends on the competition between this dissipative relaxation and the rate of cultural events, which we study in Sec.~\ref{sec:timescales}.
If all the $a_{ij}$ are positive, which is guaranteed for $J>-A$, $V\to+\infty$ both for $d\to0$ and for $d\to\infty$, and between cultural events the swarm can neither collapse nor disperse.

\subsection{Cluster scale}
\label{sec:clusterscale}
For an isolated pair, the condition $a-B/d=0$ gives $d^\ast=B/a$. This is not the size of a homogeneous swarm. The force exerted by a single partner carries a factor $1/N$, but the attractions of all the partners add coherently ($N-1$ unit vectors pointing toward the bulk give a net contribution of order $a$). As we show below, $B/a$ sets the radius of the \emph{whole cluster}, while the spacing between neighbors is smaller by a factor $\sim1/\sqrt N$.

For $N\gg1$ we call $p(\mathbf x)$ the normalized density of a population in which \emph{all pairs have the same coefficient} $a$. The velocity field is
\begin{equation}
\mathbf v(\mathbf x)=a\!\int\! p(\mathbf y)\,\frac{\mathbf y-\mathbf x}{|\mathbf y-\mathbf x|}\,\dd^2y-B\!\int\! p(\mathbf y)\,\frac{\mathbf y-\mathbf x}{|\mathbf y-\mathbf x|^2}\,\dd^2y .
\label{eq:vfield}
\end{equation}
Using $\nabla_{\mathbf x}\!\cdot[(\mathbf y-\mathbf x)/|\mathbf y-\mathbf x|]=-1/|\mathbf x-\mathbf y|$ and $\nabla_{\mathbf x}\!\cdot[(\mathbf y-\mathbf x)/|\mathbf y-\mathbf x|^2]=-2\pi\delta(\mathbf x-\mathbf y)$ (the $1/d$ repulsion is the 2D Coulomb field), we obtain
\begin{equation}
\nabla\!\cdot\mathbf v(\mathbf x)=2\pi B\,p(\mathbf x)-a\int\frac{p(\mathbf y)}{|\mathbf x-\mathbf y|}\,\dd^2y .
\label{eq:divv}
\end{equation}
For a radially symmetric density on a disk of radius $R$ the velocity is radial, $\mathbf v=v(\rho)\hat{\boldsymbol\rho}$, and $\nabla\!\cdot\mathbf v=\rho^{-1}\dd(\rho v)/\dd\rho$. Since $v(0)=0$ by symmetry, $\mathbf v$ vanishes on the support if and only if $\nabla\!\cdot\mathbf v$ vanishes there, and a stationary state requires
\begin{equation}
(\mathcal Tp)(\mathbf x)\equiv\int_{|\mathbf y|<R}\frac{p(\mathbf y)}{|\mathbf x-\mathbf y|}\,\dd^2y=\frac{2\pi B}{a}\,p(\mathbf x),\qquad|\mathbf x|<R.
\label{eq:eigen}
\end{equation}
The operator $\mathcal T$ is symmetric and has a positive kernel, so $p$ is its top (Perron--Frobenius) eigenfunction, with eigenvalue $\mu_1(R)=\mu_1(1)R$. The condition $\mu_1(R)=2\pi B/a$ fixes
\begin{equation}
R=c\,\frac{B}{a},\qquad c=\frac{2\pi}{\mu_1(1)}\simeq1.158,\qquad \mu_1(1)\simeq5.427,
\label{eq:R}
\end{equation}
where $a=A+J$ for a monocultural cluster and $a=A+J/r$ for the initial well-mixed population (Sec.~\ref{sec:model}). Outside the support $\nabla\!\cdot\mathbf v=-a\,\mathcal Tp<0$, so the flow points inward and confines the cluster, and the density jumps to zero at $|\mathbf x|=R$.
The eigenfunction decreases monotonically from the center, with $p(R)/p(0)\simeq0.57$ and $R_g/R\simeq0.675$, so that $R_g\,a/B\simeq0.78$ (Appendix~\ref{app:cluster} gives the upper bound $c\le3\pi/8$ and the numerical method). This construction identifies a stationary radial solution. It does not prove that every initial condition converges to it, although all our simulations do.

Direct simulations of the dynamics of $N$ agents reproduce the radial quantiles of the eigenfunction within $\sim\!1\%$ in the bulk, and give $R_g a/B=0.785,\,0.781,\,0.781$ for $a=0.5,\,1,\,2$ (Appendix~\ref{app:cluster}, Table~\ref{tab:cluster}).

The result with a single coefficient holds for a monocultural cluster and, in a statistical sense, for the initial random population, since the mean affinity $\bar S_i$ of agent $i$ concentrates at $1/r$ and is uncorrelated with its position. It fails once the cultures differ in abundance or become spatially organized.
We can obtain a scale relation that does not need a common coefficient from the second moment of the positions. Pairing $(i,j)$ with $(j,i)$ in $\sum_i\mathbf x_i\!\cdot\!\dot{\mathbf x}_i$ we obtain
\begin{equation}
\frac{\dd}{\dd t}\,\frac12\sum_i|\mathbf x_i|^2=-\frac1N\sum_{i<j}\bigl(a_{ij}\,d_{ij}-B\bigr),
\end{equation}
and in a stationary state (center of mass at the origin), with $\langle\cdot\rangle$ the average over pairs,
\begin{equation}
A\,\langle d\rangle+J\,\langle S\,d\rangle=B,\quad\text{i.e.}\quad \langle d\rangle=\frac{B}{A+J\Phi_w},\quad \Phi_w\equiv\frac{\langle S\,d\rangle}{\langle d\rangle}.
\label{eq:virial}
\end{equation}
This relation holds for \emph{any} distribution of cultures and any spatial arrangement. The weighted overlap can be written as $\Phi_w=\Phi+\mathrm{Cov}(S,d)/\langle d\rangle$, with $\Phi=\langle S\rangle$ and $\mathrm{Cov}(S,d)=\langle Sd\rangle-\langle S\rangle\langle d\rangle$. In a well-mixed state $S$ is uncorrelated with distance and $\Phi_w=\Phi$. Sorting is a negative correlation between affinity and distance, which lowers $\Phi_w$ below $\Phi$ and weakens the compression. If the shape of the profile does not change,
\begin{equation}
R\simeq c\,\langle d\rangle=\frac{cB}{A+J\Phi_w}\equiv\frac{cB}{\bar a}.
\label{eq:Rgen}
\end{equation}
In all the coevolving runs of Sec.~\ref{sec:coev} the virial ratio $\langle a_{ij}d_{ij}\rangle/B$ at absorption lies between $0.98$ and $1.00$.
The shape assumption behind Eq.~\eqref{eq:Rgen} fails for strongly sorted states, where $R_g\bar a/B$ grows from $0.78$ up to $1.07$.

These results have three consequences. (i) \emph{Cultural coherence compresses the swarm}, since $R\simeq cB/(A+J\Phi_w)$. Sorting lowers $\Phi_w$ below $\Phi$ and weakens this compression. (ii) $R$ does \emph{not} depend on $N$. The number density grows as $N/\pi R^2$ and the spacing between nearest neighbors is $\sim R/\sqrt N$, so the number of agents inside a fixed cultural radius grows linearly with $N$ (Sec.~\ref{sec:degree}).
Away from equilibrium an outer agent feels a nearly constant attraction of order $\bar a$, so the cluster forms and relaxes in a time $\tau_s\simeq R/\bar a=cB/\bar a^2$ (an order-of-magnitude estimate). If $R_0\gg R$ the swarm first contracts in a time $\sim R_0/\bar a$.
(iii) Two compact groups $\alpha,\beta$ at a distance $d$ feel a force per agent $(N_\beta/N)(a_{\alpha\beta}-B/d)$ toward each other. The attraction does not decay with distance while the repulsion does, so for $J>-A$ the groups cannot escape to infinity, and a multicultural state is a single bound aggregate. This property depends on the non-decaying attraction, and with a finite-range attraction the groups could separate completely. In the next subsection we show that, inside this aggregate, the groups remain at $d=B/a_{\alpha\beta}$ instead of merging.

\subsection{Bound domains}
\label{sec:domains}
We now consider a population divided into groups $\alpha$ of identical agents, with overlaps $S_{\alpha\beta}$ between groups. Inside a domain of $n_\alpha$ identical agents all the pairs have $a=A+J$, and both the self-attraction and the self-repulsion of the domain scale with $n_\alpha/N$. When the field of the other domains varies little across the domain, it then obeys Eq.~\eqref{eq:eigen} with $a=A+J$,
\begin{equation}
R_\alpha\simeq\frac{cB}{A+J}\quad\text{independently of }n_\alpha .
\label{eq:Rdom}
\end{equation}
The point-mass approximation that follows assumes internally homogeneous domains, radii small compared with the distances between centers, and an external field that varies little across each domain. Two compact domains then interact as point masses, with a force per agent $(n_\beta/N)(a_{\alpha\beta}-B/d)$, and their centers lie at the pair distance
\begin{equation}
d_{\alpha\beta}=\frac{B}{a_{\alpha\beta}}=\frac{B}{A+JS_{\alpha\beta}} .
\label{eq:dab}
\end{equation}
The length $d^\ast=B/a$, which plays no role in a homogeneous swarm, sets the bonds of a ``molecule'' of domains.
We tested Eqs.~\eqref{eq:Rdom}--\eqref{eq:dab} with two fixed cultures of $N/2$ agents each. For $J$ between $2$ and $8$ the measured distances between centers and radii of the domains agree with the predictions within $6\%$ (for $S_{\alpha\beta}=0.4$ and $J=4$, for instance, the distance between centers is $0.381$ against the predicted $0.385$).

\begin{figure}[t]
\centering
\includegraphics[width=\columnwidth]{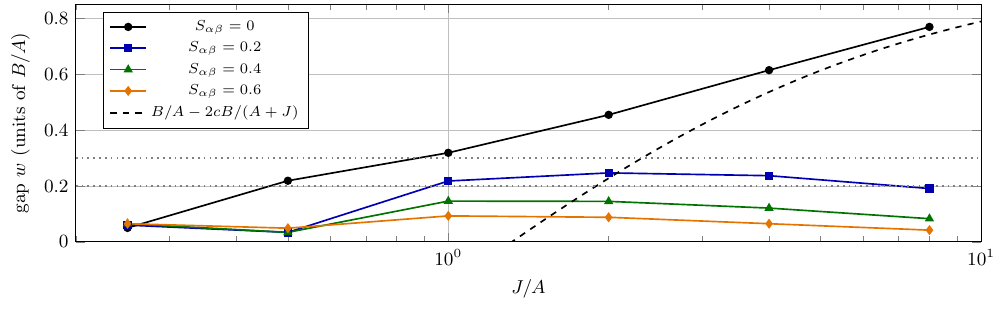}
\caption{Smallest distance between agents of two fixed cultures ($N/2$ agents each, $N=400$, $A=B=1$) after relaxation, as a function of $J$. The dotted lines indicate $r_c=0.2$ and $0.3$. For $J\lesssim0.5$ and $S_{\alpha\beta}>0$ the gap is of the order of the interparticle spacing.}
\label{fig:gap}
\end{figure}

The density is depleted between two domains. Figure~\ref{fig:gap} shows the smallest distance $w$ between agents of two fixed cultures. For $S_{\alpha\beta}=0$ the gap grows with $J$ and approaches $d_{\alpha\beta}-2R_\alpha=B/A-2cB/(A+J)$ at large $J$. For $S_{\alpha\beta}>0$ it reaches a maximum at $J\approx1$--$2$ and then shrinks together with $d_{\alpha\beta}$. For $J\ge1$ and $S_{\alpha\beta}\le0.6$ the gap changes by less than $25\%$ between $N=200$ and $N=400$, while the spacing inside the domains halves, so the gap is a property of the continuum and not an effect of discreteness. We do not have a theory for the width of the gap when $S_{\alpha\beta}>0$. The gap results from the deformation of two facing domains under unequal attractions, a free-boundary problem for two densities that Eq.~\eqref{eq:eigen} does not cover, and we use Fig.~\ref{fig:gap} as an empirical input of the contact criterion below.
The cultural contact between $\alpha$ and $\beta$ disappears when $w>r_c$. For $r_c=0.2$ this happens for $S_{\alpha\beta}\le0.2$ at $J\gtrsim1$, and for $r_c=0.3$ only for $S_{\alpha\beta}=0$.
In this way space can generate an effective confidence bound, since a culture can influence another one only if their overlap is large enough to keep the two domains within a distance $r_c$. In Sec.~\ref{sec:coev} we show that this is what happens when the cultures evolve.

% =====================================================================
\section{Culture without motion}
\label{sec:frozen}
In this section we keep the positions fixed and measure how much connectivity the cultural dynamics needs to reach consensus under each rule. Together with the compression law of Sec.~\ref{sec:cluster}, this result gives an adiabatic closure that isolates the effect of compression.

\subsection{Cultural degree}
\label{sec:degree}
Inside a cluster with the stationary profile, the mean number of agents within a distance $r_c$ of a given agent is
\begin{align}
\bar k&=(N-1)\,g\!\left(\frac{r_c}{R}\right),\label{eq:kdeg}\\
g(x)&=\iint p(\mathbf y)\,p(\mathbf y')\,\Theta_H\bigl(xR-|\mathbf y-\mathbf y'|\bigr)\,\dd^2y\,\dd^2y',\nonumber
\end{align}
where $\Theta_H$ is the Heaviside function and $g$ depends only on $x=r_c/R$. For $x\ll1$ we have $g\simeq\zeta x^2$, with $\zeta=\pi R^2\!\int p^2\,\dd^2x\simeq1.02$, and $g=1$ for $x\ge2$. Combining this result with Eq.~\eqref{eq:Rgen} we obtain
\begin{align}
\bar k(\Phi_w)&=(N-1)\,g\!\left(\frac{r_c\,(A+J\Phi_w)}{cB}\right)\label{eq:kPhi}\\
&\simeq\kappa\,(A+J\Phi_w)^2,\qquad\kappa=\frac{\zeta N r_c^2}{c^2B^2},\nonumber
\end{align}
where the quadratic form is accurate to 10\% for $r_c\lesssim R/3$.
For $N=200$, the function $g$ computed from the eigenfunction agrees with relaxed simulations within 2\% for $x\ge0.4$ and 6\% at $x=0.3$. At smaller $x$ the discrete spacing suppresses short contacts.
The global regime $\bar k=N-1$ requires $r_c\ge2R$, i.e.
\begin{equation}
A+J\Phi_w\ \ge\ \frac{2cB}{r_c}.
\label{eq:global}
\end{equation}

\subsection{Conformity}
\label{sec:conformity}
A copy that passes the similarity filter must also pass the conformity rule. In a disordered neighborhood of $n$ agents, the probability that the proposed trait passes the rule stays between $0.2$ and $0.56$ under plurality for $r\ge3$, but decays with $n$ under strict majority (Appendix~\ref{app:variants}, Table~\ref{tab:ppass}). Under strict majority, larger neighborhoods suppress imitation, and in the global regime ($r_c\ge2R$) the initial state is absorbing for $r\ge3$, because each trait is held by $\approx N/r<N/2$ agents. The difference between the two rules is simple. Strict majority requires an absolute concentration of support, while plurality only requires a relative advantage, and only the first condition becomes harder to satisfy as the neighborhood grows. It is worth mentioning that, with conformity, absorbing states can keep contacts with $0<S_{ij}<1$, which remain frozen by vetoes.

\subsection{Consensus threshold}
\label{sec:Fk}
\begin{figure*}[t]
\centering
\includegraphics[width=\textwidth]{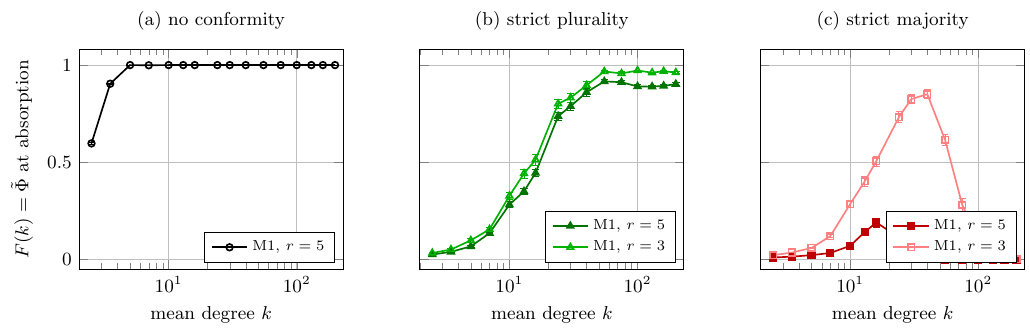}
\caption{Consensus reached by the cultural dynamics on frozen positions, $N=200$, $q=5$: rescaled overlap at absorption versus mean degree. Relaxed cluster (M1, 8 cluster realizations); Appendix~\ref{app:variants} compares it with the random geometric graph. Mean $\pm$ s.e.m.\ over 40 runs. $k=199=N-1$ is the global regime. We followed the runs without conformity for up to $2\times10^4$ attempts per agent, and all the others until absorption.}
\label{fig:Fk}
\end{figure*}

We call $F(k)$ the rescaled consensus $\tilde\Phi$ that the cultural dynamics reaches from random cultures at mean degree $k$ on frozen positions.
Figure~\ref{fig:Fk} shows $F$ on the relaxed cluster (M1), which is the geometry seen by the coevolving model, for $N=200$ and $q=5$.
Without conformity, consensus is complete for $k\ge5$ ($\tilde\Phi=0.60$ at $k=2.5$ and $0.90$ at $k=3.5$).
Under plurality $F$ grows smoothly and saturates at $\approx0.9$ ($r=5$) or $\approx0.96$ ($r=3$) for $k\gtrsim55$, with a half-height degree $k\approx16$. The plateau stays below one because the winner-take-all dynamics leaves a few frozen minority cultures.
Under strict majority $F$ is non-monotonic for $r=3$, with a maximum $0.85$ at $k\approx40$ and $\tilde\Phi\le0.02$ for $k\ge130$, where the global regime is absorbing. For $r=5$ it never exceeds $0.2$.

On a random geometric graph (M0) the same consensus requires about twice the degree, because this graph contains isolated agents and small components (Appendix~\ref{app:variants}).

\subsection{Adiabatic closure}
\label{sec:closure}
If the spatial relaxation is fast ($\Theta\ll1$), the cluster follows the culture. If, in addition, the population stays well mixed ($\Phi_w\simeq\Phi$), the consensus solves
\begin{equation}
\tilde\Phi=F\bigl(\bar k(\Phi)\bigr),\qquad \Phi=\frac1r+\Bigl(1-\frac1r\Bigr)\tilde\Phi,
\label{eq:closure}
\end{equation}
with $\bar k(\Phi)$ from Eq.~\eqref{eq:kPhi}. Starting from $\Phi=1/r$, the iteration converges to the lowest fixed point above the baseline, which is the prediction of the closure for the final consensus. By construction, the closure keeps the compression and removes the sorting. We do not use it as a prediction for the full model but as the reference against which we measure the effect of sorting.
With $F$ of Fig.~\ref{fig:Fk} (M1) and the degree law of Eq.~\eqref{eq:kdeg} for $N=200$, $A=B=1$ and $r_c=0.3$ ($\bar k=12.4$ at $J=0$), the closure predicts three behaviors. Under plurality ($r=5$) the consensus reaches $\tilde\Phi=0.87$ at $J=1$ and $\approx0.9$ beyond. Under strict majority with $r=3$ it rises to $0.85$ at $J=1$ and then falls to $\le0.13$ for $J\ge3$, since compression pushes $\bar k$ out of the window of Fig.~\ref{fig:Fk}(c). Without conformity, consensus is complete at every $J$ for $r_c=0.2$.
Compression alone would produce a positive feedback under plurality and without conformity, and a feedback that changes sign under strict majority.

% =====================================================================
\section{Coevolution}
\label{sec:coev}
We now let culture and space evolve together. Under conformity, and without conformity when the contact radius is small, the full model does the opposite of what compression alone would do. The cluster becomes denser, but the cultures lose contact with each other, and the reason is the domain geometry of Sec.~\ref{sec:domains}.

\subsection{Final consensus}
\label{sec:coevfinal}
\begin{figure*}[t]
\centering
\includegraphics[width=\textwidth]{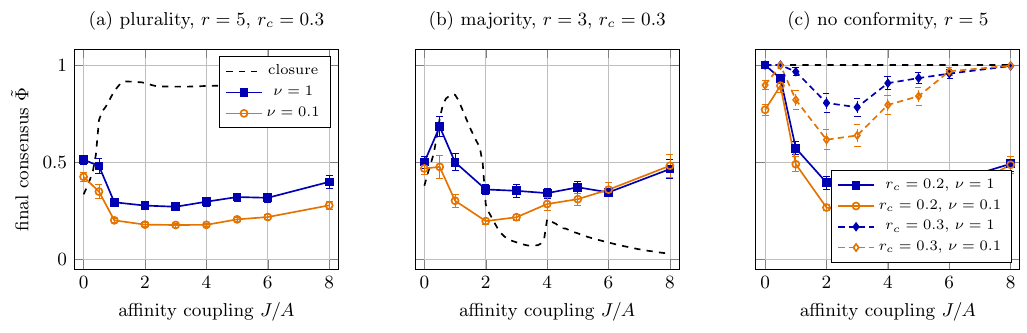}
\caption{Final consensus of the coevolving model (symbols, mean $\pm$ s.e.m.\ over 30 runs) versus the adiabatic closure, Eq.~\eqref{eq:closure} (dashed: compression without sorting), for $N=200$, $q=5$, $A=B=1$. The closure uses $F$ measured on M1 [Fig.~\ref{fig:Fk}] and the degree law, Eq.~\eqref{eq:kdeg}. In (c) the closure gives complete consensus for both contact radii, and the dashed curves show that, without conformity, the disconnection disappears when $r_c$ grows from $0.2$ to $0.3$.}
\label{fig:coev}
\end{figure*}

We simulated the full model with $N=200$, $q=5$, $A=B=1$, $R_0=cB/(A+J/r)$, and $\nu=1$ or $0.1$ ($\Theta\approx0.1$--$1$), for $J$ between $0$ and $8$ and 30 runs per point. We stop a run when no allowed copy remains and the largest velocity component is below $2\times10^{-3}$, and we call this state absorbing. Halving or quartering $\Delta t$ and $\epsilon$, or changing the initial distribution of positions, changes the final consensus by less than $0.1$ and the number of surviving cultures by less than one. All the runs with $J>0$ but one reached an absorbing state before $T=8000$.
Figure~\ref{fig:coev} compares the final consensus with the closure.
For $J=0$ the model reduces to M1 plus the initial contraction, and the consensus is of the order of $F(\bar k_0)$.
Under conformity, and without conformity for $r_c=0.2$, the result for $J\gtrsim1$ is the opposite of the closure. Although $\bar k$ grows with $J$ (from $13$ to $99$ under plurality with $r=5$), the consensus \emph{decreases}, reaches a minimum at $J\approx2$--$4$ and recovers only in part at large $J$ (Sec.~\ref{sec:coevdomains}). For $J\ge3$ and $\nu=1$ it takes values $0.27$--$0.40$ under plurality ($r=5$), $0.34$--$0.47$ under strict majority ($r=3$) and $0.31$--$0.49$ without conformity, where compression alone would give $\approx0.9$, complete consensus or, for majority, a collapse that we do not observe. Without conformity, however, the outcome depends on the contact radius. For $r_c=0.3$, the radius that we use with conformity, the consensus stays at $0.78$--$1.00$ for every $J$ at $\nu=1$, close to the closure, whereas plurality with the same radius gives $0.27$--$0.40$. Conformity is an essential ingredient of the disconnection, and we explain its role in Sec.~\ref{sec:coevdomains}.
The slower rate $\nu=0.1$, closer to the adiabatic limit, gives a lower consensus in 45 of the 48 parameter sets with $J>0$. The final states contain few cultures (typically $n_c\approx2$--$5$ for $J\ge3$) and are strongly sorted, with $\Phi_w/\Phi\approx0.2$--$0.8$ for $J\ge2$.
Three cases depart from this picture. Under plurality with $r=3$ the recovery is much stronger, and the consensus rises from $0.51$ at $J=3$ to $0.90$ at $J=8$ ($\nu=1$). Under strict majority with $r=5$, where the frozen cluster is almost inert, a small coupling \emph{raises} the consensus, from $0.03$ to $0.19$ at $J=0.5$ ($r_c=0.2$). This is due to the fact that sorted neighborhoods provide the local majorities that a random population lacks. Finally, at $J=8$ ($r_c=0.3$, $\bar k\approx73$) the same rule freezes the culture almost immediately ($n_c\approx67$).

\subsection{Final domain structure}
\label{sec:coevdomains}
\begin{figure*}[tp]
\centering
\includegraphics[width=\textwidth]{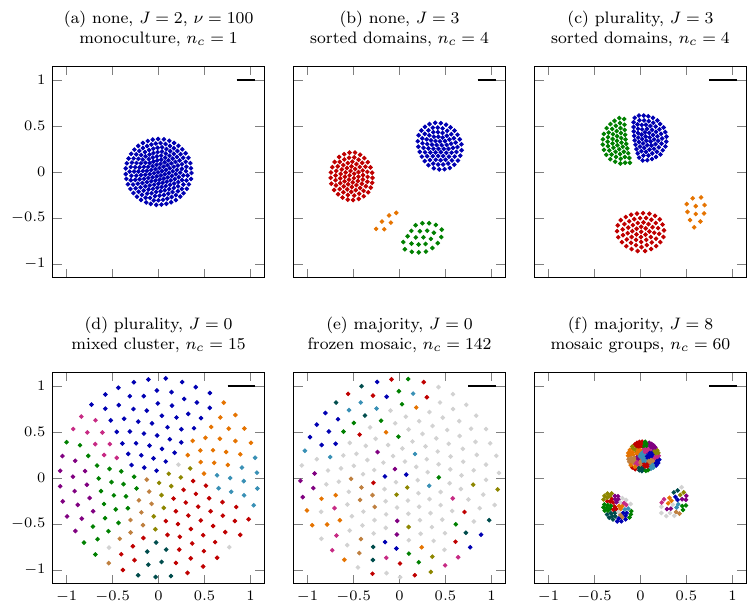}
\caption{Range of final states ($N=200$, $q=5$, $A=B=1$, $r=5$, all at absorption, same scale in all panels). Colors indicate cultures. Cultures with at least two agents take one of ten colors in order of size (colors repeat beyond the tenth culture), and cultures held by a single agent appear in light gray. The bar has length $r_c$ ($0.2$ in the top-left two panels, $0.3$ elsewhere); $\nu=1$ except in (a).
(a) Fast culture: complete consensus, and the cluster contracts to the monocultural radius $cB/(A+J)=0.39$.
(b) Four cultures of sizes 87, 83, 24 and 6; the two largest share no trait.
(c) Four cultures of sizes 75, 62, 52 and 11.
(d) Without coupling the cluster keeps the profile of Eq.~\eqref{eq:eigen}; 15 cultures (largest 45) form contiguous but unseparated patches, $\tilde\Phi=0.50$.
(e) Strict majority on the uncoupled cluster: 142 cultures, 108 of them single agents, $\tilde\Phi=0.14$.
(f) Strict majority with strong coupling: the agents condense into three compact groups (57, 113 and 30 agents, centers $0.63$ apart) whose members agree on three of the five features and remain split on the other two, where every copy is vetoed; 60 cultures (largest 9), $\bar k=81$, $\tilde\Phi=0.16$.}
\label{fig:snap}
\end{figure*}

Figure~\ref{fig:snap} shows the range of final states. At one extreme, when culture is much faster than motion [panel (a), Sec.~\ref{sec:timescales}], the population reaches consensus and the cluster contracts to the monocultural size. At the other extreme, strict majority with $r=5$ leaves a mosaic of many cultures, because it vetoes most copies. On the uncoupled cluster [panel (e)] 142 cultures survive, most of them formed by single agents. With strong coupling [panel (f)] the agents sort according to the features on which they agree. They form three compact groups that are internally uniform on three features and frozen in a mosaic of 60 cultures on the other two. Without coupling, plurality produces contiguous patches that are not separated in space [panel (d)]. In the generic coupled case [panels (b) and (c)] the surviving cultures form compact domains of identical agents, and the contacts between domains are rare.
Without conformity, absorbing states can only have contacts with $S_{ij}\in\{0,1\}$, and the domains are out of each other's reach. The mean smallest distance between agents of different cultures is $0.26$--$0.37>r_c=0.2$ for $J\ge2$, and it falls below $r_c$ only between cultures that share no trait, while the spacing inside the domains shrinks from $0.14$ ($J=0$) to $0.02$ ($J=8$).

\begin{figure}[t]
\centering
\includegraphics[width=\columnwidth]{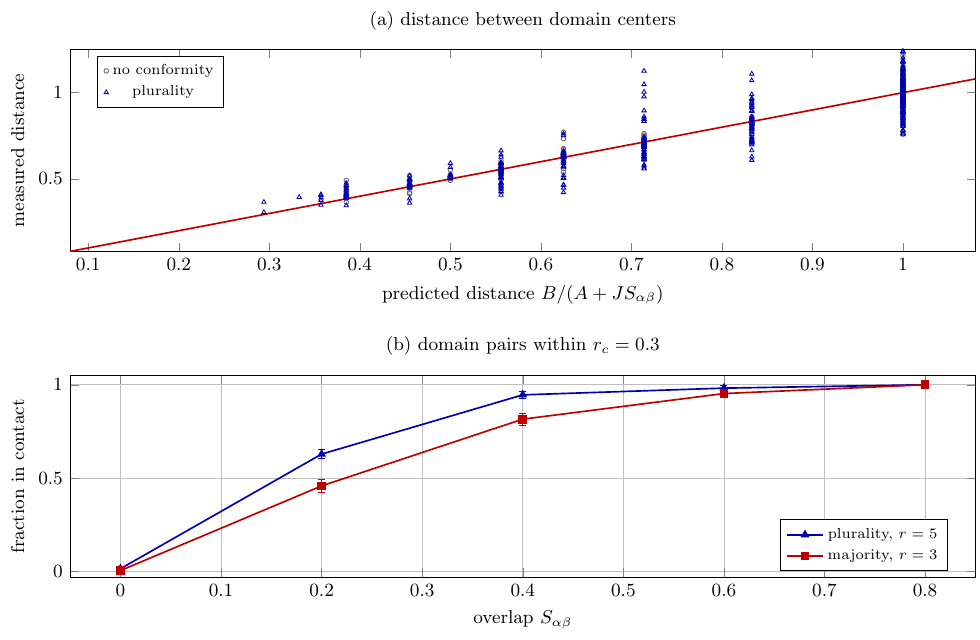}
\caption{Statistics of the surviving domains in the coevolving model ($N=200$, $q=5$, $A=B=1$, $\nu=1$, 30 runs per value of $J$). (a) Distance between the centers of pairs of domains with at least 15 agents each, for $J=1$--$8$, against Eq.~\eqref{eq:dab} (line); random subset of 450 pairs per rule ($r=5$; $r_c=0.2$ without conformity, $0.3$ under plurality). (b) Fraction of pairs of surviving domains whose smallest distance is below $r_c=0.3$, as a function of their overlap, pooled over $J=1$--$6$ (binomial errors).}
\label{fig:dom}
\end{figure}

These domains follow the laws of Sec.~\ref{sec:domains}. Figure~\ref{fig:dom}(a) compares the distance between the centers of every pair of surviving domains (at least 15 agents each) with Eq.~\eqref{eq:dab}, for $J=1$--$8$ at $\nu=1$. The ratio between the measured and the predicted distance is $1.01\pm0.12$ (mean $\pm$ s.d.\ over 1426 pairs), and $78\%$ of the pairs lie within $10\%$ of the prediction.
The gaps of Fig.~\ref{fig:gap} decide which cultures keep in contact. Figure~\ref{fig:dom}(b) shows the fraction of pairs of surviving domains that remain within $r_c=0.3$ of each other under conformity. Domains that share no trait are almost never in contact ($2\%$ under plurality), those with $S_{\alpha\beta}=0.2$ are in contact in about half of the cases, and those with $S_{\alpha\beta}\ge0.4$ are almost always in contact, but their copies are vetoed. Without conformity these contacts would keep exchanging traits, and this is why the consensus without conformity at $r_c=0.3$ remains high.
The disconnection has two sources. The gaps cut the contacts between domains with small overlap, and conformity freezes the contacts between domains with larger overlap. Without conformity only the first source acts, and the population disconnects only when $r_c$ is smaller than the gaps between domains that share traits, as for $r_c=0.2$. For $r_c=0.3$ the effective confidence bound lies between $S_{\alpha\beta}=0$ and $0.4$, in agreement with Fig.~\ref{fig:gap}, where only domains with $S_{\alpha\beta}=0$ separate at this contact radius. Without conformity ($r_c=0.2$) no pair of surviving domains is in contact, and 754 of the 756 surviving pairs have $S_{\alpha\beta}\le0.4$ [see also Fig.~\ref{fig:snap}(b)]. At large $J$ the gaps between domains that share traits close below $r_c$, and this explains the partial recovery of consensus in Fig.~\ref{fig:coev} and its strength under plurality with $r=3$.

\subsection{Network fragmentation}
\label{sec:network}
The contact graph, with links between agents at a distance $d_{ij}<r_c$, is a random geometric graph that the motion rewires, so the model belongs to the class of coevolving (adaptive) networks~\cite{gross2008}. In our model there is no rewiring rule, and the links disappear when the gaps of Sec.~\ref{sec:domains} open.

\begin{figure*}[t]
\centering
\includegraphics[width=\textwidth]{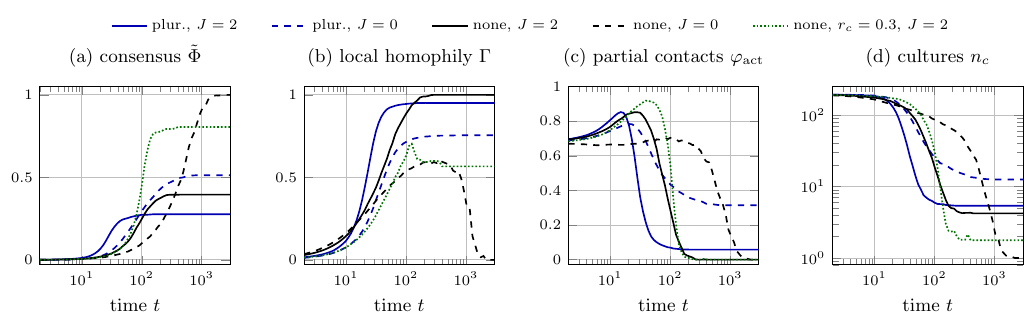}
\caption{Approach to absorption, mean over 30 runs of the C code ($N=200$, $q=r=5$, $A=B=1$, $\nu=1$, $\Delta t=0.05$; plurality with $r_c=0.3$, no conformity with $r_c=0.2$ and, dotted, with $r_c=0.3$). After absorption we keep each run at its final value. (b) We set $\Gamma=0$ when $\Phi=1$, which is why it vanishes at late times for no conformity with $J=0$.}
\label{fig:ts}
\end{figure*}

Figure~\ref{fig:ts} follows the approach to absorption (C code, 30 runs per case) for plurality ($r_c=0.3$) and no conformity ($r_c=0.2$), with $J=0$ and $J=2$, and for no conformity with $r_c=0.3$ at $J=2$. Besides $\tilde\Phi$, the figure shows the local homophily $\Gamma=(\langle S\rangle_{d<r_c}-\Phi)/(1-\Phi)$, the fraction $\varphi_{\rm act}$ of contacts with $0<S_{ij}<1$ (the links along which Axelrod's rule could still act) and the number of cultures.
With $J=2$ and plurality, $\Gamma$ reaches $0.91$ by $t\approx50$, while $\tilde\Phi$ stalls at $0.27$, and $\varphi_{\rm act}$ drops from $0.70$ to $0.06$. Without conformity at $r_c=0.2$, $\Gamma$ reaches $0.89$ by $t\approx100$, $\tilde\Phi$ is $0.25$ at that time and ends at $0.40$, and $\varphi_{\rm act}$ drops to zero. In both cases $\bar k$ \emph{grows} (from $10$ to $24$ without conformity) because the domains contract. The contacts with partial overlap disappear because the agents move apart before they reach an agreement. Without conformity at $r_c=0.3$ the same sorting takes place, but the contacts between domains that share traits survive and keep exchanging traits, and the consensus reaches $0.81$.
With $J=0$, instead, $\varphi_{\rm act}$ stays near $0.67$ until consensus forms (no conformity) or stays at $0.31$ (plurality), where vetoes freeze the remaining partial contacts.
The coupling also shortens the time to absorption, from $T_{\rm abs}\approx490$ to $200$ under plurality and from $\approx1240$ to $280$ without conformity.

\begin{figure}[t]
\centering
\includegraphics[width=\columnwidth]{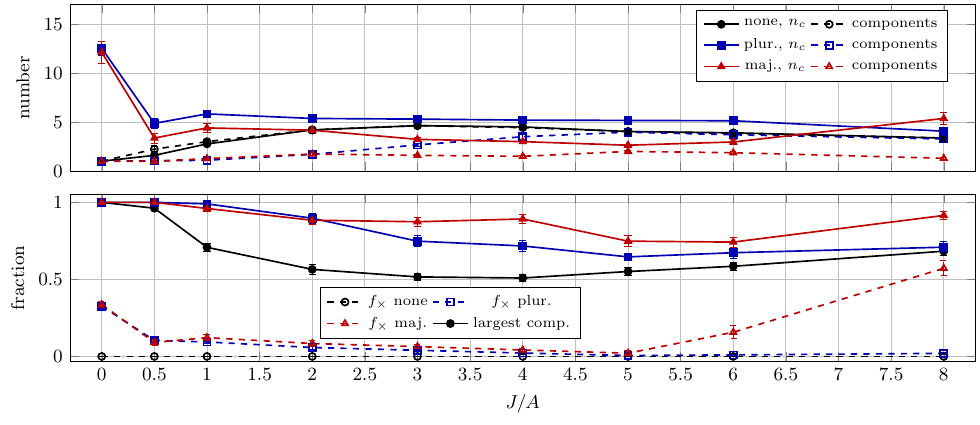}
\caption{Final contact network versus $J$ (C code, 30 runs per point, $\nu=1$; no conformity: $r=5$, $r_c=0.2$; plurality: $r=5$, $r_c=0.3$; strict majority: $r=3$, $r_c=0.3$). Top: number of cultures (solid) and of connected components of the contact graph (dashed). Bottom: fraction $f_\times$ of contacts between different cultures (dashed) and fraction of agents in the largest component (solid).}
\label{fig:net}
\end{figure}

Figure~\ref{fig:net} shows the final contact graphs (C code, 30 runs per point). We call $f_\times$ the fraction of contacts between different cultures. Without conformity these contacts are almost absent in the absorbing states with $J>0$ ($f_\times\le0.002$, and the rare exceptions join cultures that share no trait), and the number of connected components equals the number of cultures in $96\%$ of the runs. The network is fully fragmented, with one component per culture, and the largest component holds $51$--$68\%$ of the agents for $J\ge2$. Under plurality the fragmentation is gradual. The fraction $f_\times$ falls from $0.33$ at $J=0$ to $0.10$ at $J=0.5$--$1$ and to $\le0.06$ for $J\ge2$, and the graph splits into $3$--$4$ components on average for $J\ge3$. Under strict majority with $r=3$ the graph stays mostly connected (at most two components on average, with a largest component that holds at least $74\%$ of the agents), and at $J=8$, where $\bar k\approx141$ approaches the global regime, more than half of the contacts again join different cultures.
Under conformity, instead, contacts between cultures can survive, but vetoes freeze them. In both cases the cultures stop exchanging traits, but only without conformity is the contact network itself fragmented.
In the language of coevolving networks, the model is in a fragmented regime for $J\gtrsim1$ at $\nu\le1$. The cultural rate plays the role of the inverse of the rewiring rate, and the consensus that we recover at large $\nu$ in Fig.~\ref{fig:nu} corresponds to the connected regime, in which culture equilibrates faster than the network rearranges.

\subsection{Time scales}
\label{sec:timescales}
\begin{figure*}[t]
\centering
\includegraphics[width=\textwidth]{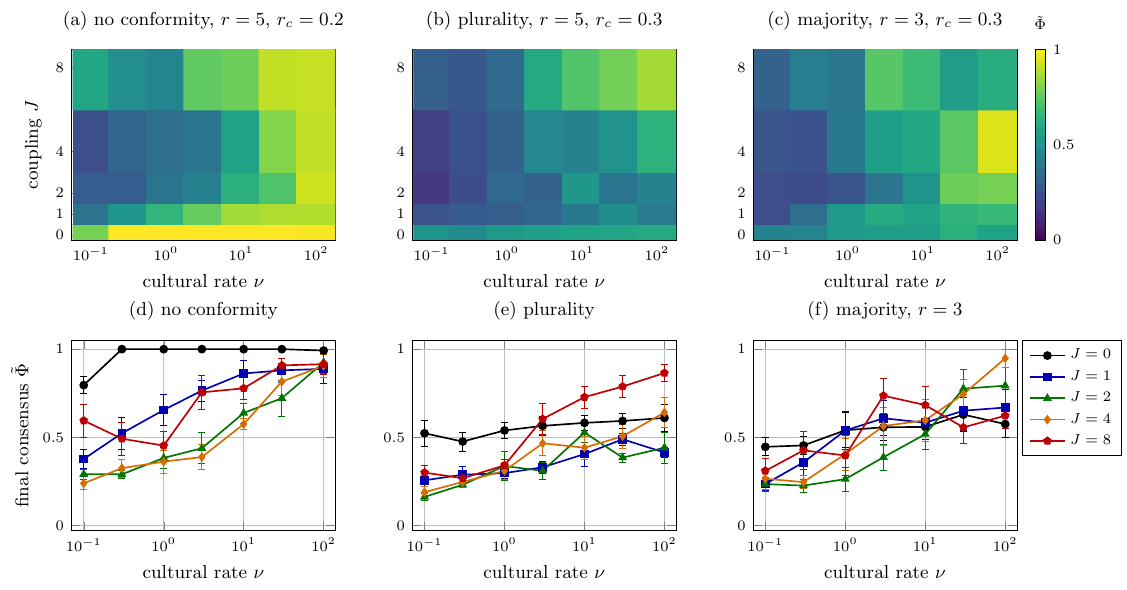}
\caption{Final consensus in the plane of the cultural rate $\nu$ and the coupling $J$ ($N=200$, $q=5$, $A=B=1$, 8 runs per point). Top: color map of $\tilde\Phi$. Bottom: $\tilde\Phi$ versus $\nu$ for $J=0$, $1$, $2$, $4$ and $8$ (mean $\pm$ s.e.m.). (a,d) No conformity, $r=5$, $r_c=0.2$. (b,e) Plurality, $r=5$, $r_c=0.3$. (c,f) Strict majority, $r=3$, $r_c=0.3$. The relaxation time $\tau_s=cB/\bar a_0^2$, with $\bar a_0=A+J/r$, goes from $1.16$ at $J=0$ to $0.17$ at $J=8$.}
\label{fig:nu}
\end{figure*}

The closure assumes that the cluster follows the culture while staying well mixed. In the adiabatic regime these two assumptions are incompatible. Whenever neighbors become similar their mutual attraction grows by $J/q$ per shared trait, and the spatial dynamics, being fast, condenses them immediately. Sorting is part of the adiabatic response, and Eq.~\eqref{eq:closure} with $\Phi_w=\Phi$ describes the opposite limit.
Consensus without conformity takes $\sim10^3$ attempts per agent on the frozen cluster ($T\approx1200$ at $\nu=1$, $r_c=0.2$), whereas sorting takes a few relaxation times.
Figure~\ref{fig:nu} maps the final consensus in the plane $(\nu,J)$. For every rule and every $J>0$ the consensus grows with $\nu$, and it approaches the closure only for $\nu\gtrsim10$--$100$, when culture orders before the swarm rearranges. Without conformity at $J=2$, $\tilde\Phi$ goes from $0.29$ at $\nu=0.1$ to $0.64$ at $\nu=10$ and $0.92$ at $\nu=100$.
In this limit of fast culture compression helps, as in the closure. At $\nu=100$ the consensus at $J=8$ exceeds that at $J=0$ under plurality ($0.86$ against $0.61$), and under strict majority with $r=3$ the consensus at $J=4$ reaches $0.95$, against $0.57$ at $J=0$. Under plurality with $J=1$ and $2$, on the contrary, the consensus stays below its value at $J=0$ up to $\nu=100$ ($0.41$--$0.44$ against $0.61$), far from the closure ($0.91$ at $J=2$). The closure is then not the limit $\nu\to\infty$ of the model at the rates that we can simulate, since it removes sorting by construction.
Plotted against $\Theta=\nu\tau_s$, with $\tau_s=cB/\bar a_0^2$ evaluated in the initial state, the curves of different $J$ do not collapse, and the spread between them is slightly larger than against $\nu$. The dependence on $J$ is then not only a change of time scale, since $J$ also sets the distances between domains and the gaps that cut the contacts (Sec.~\ref{sec:coevdomains}).

\subsection{System size}
\label{sec:size}
\begin{figure}[t]
\centering
\includegraphics[width=\columnwidth]{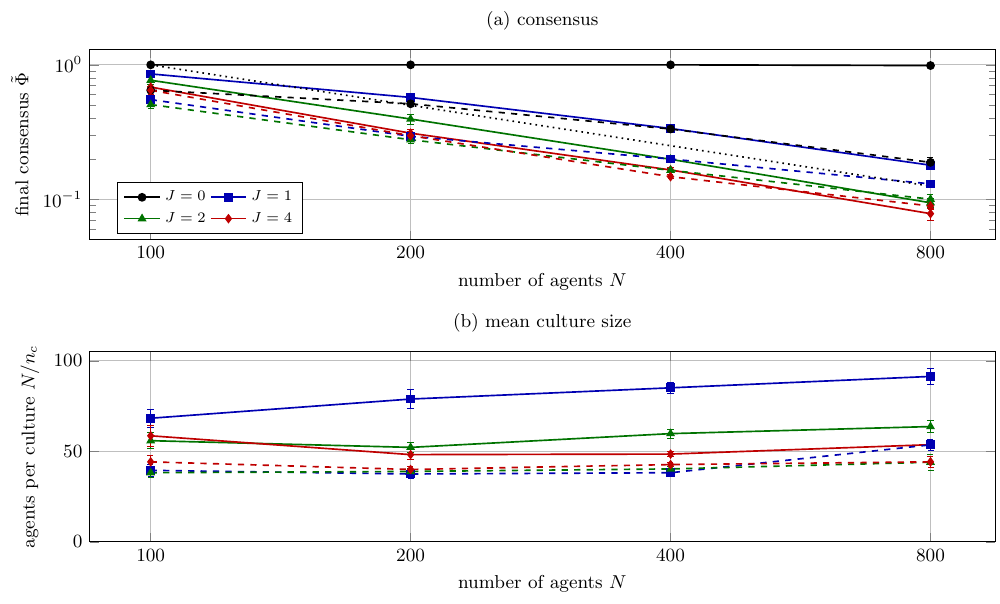}
\caption{Size dependence at fixed degree ($r_c\propto N^{-1/2}$, with $r_c=0.2$ without conformity and $0.3$ under plurality at $N=200$; $q=r=5$, $A=B=1$, $\nu=1$; 30 runs per point, 12 at $N=800$). Solid: no conformity. Dashed: plurality. (a) Final consensus. (b) Mean number of agents per culture, $N/n_c$, for $J>0$. The dotted line in (a) has slope $-1$.}
\label{fig:nscale}
\end{figure}

At fixed degree, the disconnection becomes stronger with $N$ (Fig.~\ref{fig:nscale}). We keep the mean degree at $J=0$ fixed by taking $r_c\propto N^{-1/2}$, with $r_c=0.2$ without conformity and $0.3$ under plurality at $N=200$, and go from $N=100$ to $800$. Without conformity the consensus at $J=0$ is complete for all sizes, whereas at $J=2$ it falls from $0.77$ at $N=100$ to $0.40$, $0.20$ and $0.09$ at $N=200$, $400$ and $800$, so the trend is due to sorting alone. Under plurality part of the trend is already present at $J=0$, as on M0 (Appendix~\ref{app:variants}). For $J>0$ the consensus decreases approximately as $1/N$, and the mean number of agents per culture, $N/n_c$, stays approximately constant, at $50$--$65$ without conformity and $40$--$45$ under plurality for $J=2$ and $4$. The domains have a characteristic size in number of agents, set by $J$ and $r_c$ and not by $N$, and a larger system holds more domains of the same size. At fixed degree the consensus should then vanish for $N\to\infty$, although we cannot exclude a slow growth of the domain size at larger $N$ (it grows from $68$ to $91$ agents without conformity at $J=1$).

% =====================================================================
\section{Discussion}
\label{sec:disc}

The correspondence with swarmalators~\cite{okeeffe2017} is $\cos(\phi_j-\phi_i)\to S_{ij}$, and the monocultural cluster corresponds to static synchrony.
Since Eq.~\eqref{eq:motion} is a gradient flow at fixed cultures, the spatial dynamics alone has no analogue of the active phase wave. In the full model the motion stops when culture freezes.
The sorted state resembles the static phase wave of swarmalators, in which the agents are ordered in space according to their phase. With discrete overlaps this ordering becomes a set of compact domains, and since imitation stops at absorption, the domains freeze.
The chain coherence $\to$ compression $\to$ degree $\to$ consensus could produce abrupt transitions without higher-order terms~\cite{anwar2024,skardal2020,battiston2021}, but in this model sorting overrides it, except when culture is much faster than motion.

The fragmentation of Sec.~\ref{sec:network} is the continuous-space analogue of the fragmentation transition of coevolving voter and Axelrod models~\cite{holme2006,vazquez2008,gracia2011,centola2007}, but the network changes in a different way. In the coevolving models a single network carries the influence and is rewired, and the new partner is chosen at random or by a local rule. In our model the force acts on a complete weighted network, with weights $a_{ij}$, and imitation acts on the geometric contact network, so each agent moves toward all the agents with which it shares traits, even without contact. The rewiring is also local and has inertia, since an agent reaches a new partner only by moving through the swarm, and its time scale $\tau_s$ follows from $A$, $J$ and $B$.
The links between different cultures do not disappear one at a time with a given probability. They disappear together when a whole domain condenses and the gap opens, and whether a link survives depends on $S_{\alpha\beta}$, $J$ and $r_c$. This collective loss of links produces the emergent confidence bound that we discuss below. The number of links is not conserved either, as it is in the models of Refs.~\cite{holme2006,vazquez2008}. Fragmentation \emph{increases} the mean degree, Eq.~\eqref{eq:kPhi}, because the force that cuts the links between dissimilar agents also compresses the homogeneous components.

Models that combine cultural dynamics with mobility on a lattice, such as Schelling's model~\cite{schelling1971} and the Axelrod--Schelling model~\cite{gracia2009}, move agents between empty sites according to a rule of dissatisfaction, and the lattice fixes the number of potential contacts. These works, and the coevolution of cultural groups~\cite{centola2007}, found that mobility guided by homophily preserves diversity, and our results agree with them. The off-lattice formulation adds two effects that a lattice cannot produce. The number of contacts becomes a dynamical variable coupled to culture, which gives the compression, and a small overlap becomes a metric gap larger than $r_c$, which gives an effective confidence bound. In bounded-confidence models~\cite{deffuant2000,hegselmann2002} this bound is a parameter, whereas here it emerges from the geometry, Eq.~\eqref{eq:dab} and Fig.~\ref{fig:dom}, even though the force never decays.
Conformity brings the problem close to majority-vote and plurality dynamics. On frozen geometries it raises the degree needed for consensus (plurality) or confines consensus to a window (strict majority). In the coevolving model conformity and sorting act together (Sec.~\ref{sec:coevdomains}), and under strict majority sorting can even supply the local support that conformity requires.

The closest physical analogue of our model is cell sorting by differential adhesion~\cite{steinberg2007}. Cell types that adhere more strongly to their own kind than to others demix into compact tissues, as immiscible liquids do, and $J$ plays the role of the difference between self-adhesion and cross-adhesion. Cell types, however, do not change by contact, whereas in our model the internal state is copied. Domains that share traits have a counterpart in biomolecular condensates that share components and still remain immiscible~\cite{jacobs2021}, and the methods developed for that problem may help to build the missing theory of the gap between domains with $S_{\alpha\beta}>0$.
In social systems the main control parameter of the model, $\nu\tau_s$, has an empirical counterpart in the ratio between the rates of social influence and of social selection, which stochastic actor-based models estimate from longitudinal data. For cultural tastes in an online network selection dominates influence~\cite{lewis2012}, which is the regime where the model predicts frozen diversity, and conformity of the plurality type has been measured in wild birds~\cite{aplin2015}. Applications to residential segregation within a city, where $A$ would represent the global attraction of the city and $J$ the homophilic preference, or to echo chambers on online platforms~\cite{cinelli2021}, are natural, but they would require an empirical calibration.

% =====================================================================
\section{Conclusions}
\label{sec:concl}
We have analyzed a simple model in which an Axelrod-type cultural dynamics, with conformity, is carried by agents that move in open space under the swarmalator force. For fixed cultures the model is a gradient flow, and we obtained the radius of the single cluster, $R\simeq cB/\bar a$, an exact virial identity that holds for any distribution of cultures, and the geometry of a population with several cultures, whose domains have radius $cB/(A+J)$ and lie at the pair distance $B/(A+JS_{\alpha\beta})$.

The coupling between culture and space acts through two channels with opposite effects. On the one hand, the mean affinity compresses the swarm and increases the number of cultural contacts, and this channel alone would drive the population toward consensus. On the other hand, the differences in affinity sort the agents into compact domains, and the gaps between domains cut the contacts between cultures that share few traits. Sorting dominates once $J$ is of the order of $A$, and conformity freezes the contacts that sorting leaves between cultures with larger overlap. Without conformity the population disconnects only when the contact radius is smaller than the gaps between domains that share traits. The consensus reaches a minimum at $J\approx2$--$4$, recovers in part at larger $J$, when these gaps close, and approaches the closure only when culture evolves much faster than the swarm rearranges. The final state is a dense and bound aggregate of a few cultures that no longer exchange traits, spatially aggregated but culturally disconnected. The confidence bound of bounded-confidence models appears here as the overlap below which the gap between two domains exceeds the contact radius. At fixed degree the domains have a characteristic size in number of agents, and the consensus decreases approximately as $1/N$.

The results for fixed cultures are analytical. The cluster radius and the virial identity are exact, and the geometry of the domains rests on a point-mass approximation that the final states of the coevolving runs reproduce within about $12\%$. The rest of the results are numerical. The width of the gaps and the consensus of the coevolving model, with its dependence on $J$, $\nu$ and $N$, come from simulations with 30 runs per point, and they depend little on the integration step and on the initial geometry (Sec.~\ref{sec:coevfinal}).

There is however a caveat: the single bound aggregate relies on an attraction that does not decay with distance. With a finite-range attraction we expect sorting to persist, and domains with a small overlap could even separate completely, but the compression channel would weaken, and with it the competition that we describe here.

Other assumptions of the model open natural extensions. We draw the initial cultures uniformly at random, while empirical cultural profiles are ultrametric, a structure that restricts convergence in the Axelrod model to disjoint groups~\cite{valori2012}. Since the distance between domains decreases with their overlap, Eq.~\eqref{eq:dab}, we expect such profiles to produce domains clustered hierarchically in space. Cultural drift can restore contacts between domains and should turn the frozen state into a fluctuating one. Non-reciprocal couplings would break the gradient structure, and continuous traits would remove the discreteness of the overlaps. A theory of the gap between domains that share traits would complete the analytical description, and larger systems would tell whether the characteristic size of the domains persists.

\begin{acknowledgments}
The authors acknowledge financial support from CONICET and CNEA. All public Institutions from Argentina.
\end{acknowledgments}

% =====================================================================
\appendix

\section{Cluster radius}
\label{app:cluster}

For a radial density $p(\rho)$, $(\mathcal Tp)(\rho)=\int_0^R K_0(\rho,\rho')\,p(\rho')\,\rho'\,\dd\rho'$ with $K_0(\rho,\rho')=\int_0^{2\pi}\dd\varphi\,(\rho^2+\rho'^2-2\rho\rho'\cos\varphi)^{-1/2}=\dfrac{4}{\rho+\rho'}K\!\bigl(\tfrac{4\rho\rho'}{(\rho+\rho')^2}\bigr)$, where $K(m)$ is the complete elliptic integral of the first kind with parameter $m$. The kernel $K_0$ has a logarithmic singularity at $\rho=\rho'$.

For the trial function $p=1$ the Rayleigh quotient on the unit disk is $\iint\dd^2x\,\dd^2y/|\mathbf x-\mathbf y|\big/\!\int\dd^2x=16/3$, so that $\mu_1\ge16/3$ and $c=2\pi/\mu_1\le3\pi/8\approx1.178$. The same value follows from balancing forces at the edge of a uniform disk. Gauss's law for the $1/d$ repulsion gives $B/R$, and the attraction at $\mathbf x=(R,0)$ is $\tfrac{8}{3\pi}a$, so $B/R=\tfrac{8}{3\pi}a$.

We discretize $\rho\in(0,1)$ with $M$ midpoint cells of width $h=1/M$, replace the singular diagonal by its cell integral, $2[\,h\ln(8\rho_i)+h(1-\ln(h/2))\,]$ (from $K_0\simeq(2/\rho)[\ln8\rho-\ln|\rho-\rho'|]$), symmetrize with weights $\sqrt\rho$ and diagonalize. The top eigenvalue converges as
\begin{center}
\begin{tabular}{@{}lcccc@{}}
\toprule
$M$ & 200 & 400 & 800 & 1600\\\midrule
$\mu_1(1)$ & 5.4256 & 5.4262 & 5.4266 & 5.4268\\
$c=2\pi/\mu_1$ & 1.1581 & 1.1579 & 1.1579 & 1.1578\\
\bottomrule
\end{tabular}
\end{center}
The eigenfunction gives $p(R)/p(0)\simeq0.57$, $R_g/R\simeq0.675$ and $\zeta\simeq1.02$, and by sampling it we obtain the function $g(x)$ of Eq.~\eqref{eq:kdeg}. In the interior the attraction of a uniform disk is not proportional to $\rho$ while the repulsion is ($B\rho/R^2$), which is why the exact profile is not uniform.

Table~\ref{tab:cluster} compares the eigenfunction with direct simulations of the $N$-agent dynamics, and the cluster radius scales as $1/a$.

\begin{table}[h]
\centering
\small
\caption{Radial quantiles of the stationary cluster in units of $B/a$. Simulation: Eq.~\eqref{eq:motion} with $J=0$, $a=A=B=1$, softening $10^{-3}$, $\Delta t=0.05$, $T=25$, initial positions uniform in a square of side 3; mean over 3 seeds (standard deviation $\le0.005$).}
\label{tab:cluster}
\begin{tabular}{@{}lccccc@{}}
\toprule
Fraction of agents within radius & 25\% & 50\% & 75\% & 90\% & 99\%\\\midrule
Eigenfunction, Eq.~\eqref{eq:eigen} & 0.527 & 0.765 & 0.964 & 1.079 & 1.149\\
Simulation, $N=250$ & 0.526 & 0.763 & 0.956 & 1.085 & 1.098\\
Simulation, $N=500$ & 0.528 & 0.765 & 0.964 & 1.100 & 1.116\\
Simulation, $N=1000$ & 0.526 & 0.765 & 0.966 & 1.070 & 1.128\\
\bottomrule
\end{tabular}
\end{table}

The agreement is within $\sim\!1\%$ in the bulk. The edge quantile approaches the value of the eigenfunction as $N$ grows, as expected from the discreteness of the outermost agents.

% ---------------------------------------------------------------------
\section{Frozen positions}
\label{app:variants}

For a neighborhood of $n$ agents whose other traits are uncorrelated (the initial state), the probability $P_{\rm pass}(n)$ that $\sigma_j$ satisfies the rule follows from a multinomial sum over the $n-1$ other neighbors. For strict majority it reduces to $\Pr[1+\mathrm{Bin}(n-1,1/r)>n/2]$. Table~\ref{tab:ppass} gives both cases.

\begin{table}[t]
\centering
\small
\setlength{\tabcolsep}{3.5pt}
\caption{Probability that an attempt passing the similarity filter also passes conformity in the initial (uncorrelated) state, as a function of the neighborhood size $n$. For $r=2$ both rules coincide.}
\label{tab:ppass}
\begin{tabular}{@{}lcccccccc@{}}
\toprule
rule & $r\backslash n$\! & 2 & 3 & 4 & 5 & 6 & 8 & 12\\\midrule
both & 2 & 0.500 & 0.750 & 0.500 & 0.688 & 0.500 & 0.500 & 0.500 \\
plur. & 3 & 0.333 & 0.556 & 0.481 & 0.407 & 0.457 & 0.397 & 0.414 \\
plur. & 5 & 0.200 & 0.360 & 0.392 & 0.334 & 0.288 & 0.308 & 0.277 \\
maj. & 3 & 0.333 & 0.556 & 0.259 & 0.407 & 0.210 & 0.173 & 0.122 \\
maj. & 5 & 0.200 & 0.360 & 0.104 & 0.181 & 0.058 & 0.033 & 0.012 \\
\bottomrule
\end{tabular}
\end{table}

Under plurality the initial state of the global regime is not absorbing, and on each feature the currently most frequent trait spreads while the others are blocked.

The random geometric graph (M0) needs about twice the degree for the same consensus, with $F=0.29$ against $0.74$ at $k=24$ under plurality for $r=5$, and $0.59$ at $k=5$ against $0.60$ at $k=2.5$ without conformity.
The relaxed cluster is nearly a triangular lattice, without isolated agents or degree fluctuations, and $80\%$ of its agents belong to the giant contact component already at $k=2.5$, whereas M0 breaks into small components below $k\approx4.5$.
On M0 the half-height degree under plurality grows with system size, from $k\approx20$ at $N=100$ to $k\approx85$ at $N=800$, so consensus at fixed degree weakens as $N$ grows.

Without conformity, absorbing states (spatial rest) require every contact pair to have $S_{ij}\in\{0,1\}$. In the global regime, $n_c$ pairwise-disjoint cultural vectors need $n_c$ distinct traits on each feature, which gives the exact bound $n_c\le r$. For local neighborhoods the bound applies to every set of mutually adjacent domains.
This bound does \emph{not} hold under conformity, where contact pairs with $0<S_{ij}<1$ can be frozen by vetoes. In the coevolving model the gaps of Sec.~\ref{sec:domains} remove the contacts altogether, so even pairs of cultures with $0<S_{\alpha\beta}<1$ can coexist.

% =====================================================================
%\section*{Data availability}
%The simulation codes, written in C and Python, and the data underlying the figures are available from the authors upon %reasonable request.

% =====================================================================

\end{document}